\documentclass[letterpaper, 10 pt, conference]{ieeeconf}  

\IEEEoverridecommandlockouts                              

\usepackage{epsfig} 
\usepackage{mathptmx} 
\usepackage{times} 

\usepackage{amsmath,amssymb,amsfonts}
\usepackage{algorithmic}
\usepackage{graphicx}
\usepackage{textcomp}
\usepackage[normalem]{ulem} 
\usepackage{xcolor}
\usepackage{tikz}
\usetikzlibrary{automata,positioning}
\usetikzlibrary{arrows.meta, positioning, calc, fit, shapes.geometric}
\usepackage{subcaption}
\usepackage{array}
\usepackage{amsmath}
\let\IEEEproof\proof
\let\endIEEEproof\endproof

\let\proof\relax
\let\endproof\relax

\usepackage{amsthm}

\let\proof\IEEEproof
\let\endproof\endIEEEproof
\theoremstyle{definition}

\usepackage{hyperref}
\usepackage{algorithm}
\usepackage{algorithmic,balance}

\def\GR#1{{\color{blue}#1}}

\newtheorem{definition}{\textbf{Definition}}

\title{\LARGE \bf
A Comparative Study of Optimization Approaches for Model Predictive Supervisory Control in UTM*
}

\author{Hanna S. Vilela$^{1}$, Matheus P. Loures$^{2}$, Sabino F. Roselli$^{3}$, Guilherme V. Raffo$^{2,4}$ and Patrícia N. Pena$^{2,4}$
\thanks{*This work received financial support from CAPES (PROEX), CNPq (grants 317058/2023-1 and 422143/2023-5), and FAPEMIG (grant APQ-02337-26 and fellowship APQ-06580-24). The support of the Ministry of Science, Technology and Innovation (MCTI), the Swedish-Brazilian Research and Innovation Centre (CISB), and Saab AB are also gratefully acknowledged.}
\thanks{$^{1}$Hanna S. Vilela is with the Control and Automation Engineering Program, Universidade Federal de Minas Gerais, Belo Horizonte, Brazil.
{\tt\footnotesize hvilela@ufmg.br}}%
\thanks{$^{2}$Matheus P. Loures, Guilherme V. Raffo and Patrícia N. Pena are with the Graduate Program of Electrical Engineering, Universidade Federal de Minas Gerais, Belo Horizonte, Brazil.
{\tt\footnotesize mploures@ufmg.br}}%
\thanks{$^{3}$Sabino F. Roselli is with the Department of Electrical Engineering, Chalmers University of Technology, Gothenburg, Sweden.
{\tt\footnotesize rsabino@chalmers.se}}%
\thanks{$^{4}$Guilherme V. Raffo and Patrícia N. Pena are with the Department of Electronics Engineering, Universidade Federal de Minas Gerais, Belo Horizonte, Brazil.
{\tt\footnotesize \{raffo, ppena\}@ufmg.br}}%
}

\begin{document}

\maketitle
\thispagestyle{empty}
\pagestyle{empty}

\begin{abstract}
This work investigates the impact of solver and optimization approaches on a hierarchical and distributed Model Predictive Supervisory Control (MPSC) framework for multi-agent Unmanned Aircraft System Traffic Management (UTM). Because the standard finite-horizon MPSC problem formulated as Mixed-Integer Linear Programming (MILP) exhibits a predominantly discrete and combinatorial structure, we develop equivalent formulations using Satisfiability Modulo Theories (SMT) with optimization extension and Constraint Programming with boolean Satisfiability (CP-SAT). Both formulations preserve the same plant dynamics, cost functions, and UTM constraints. The approaches are benchmarked in a four-UAV case study across varying prediction horizons, evaluating wall-clock solve times, cumulative state costs, and timeout rates. Numerical results show that CP-SAT consistently achieves the lowest computational overhead, certifies optimality across all horizons, and preserves consistent closed-loop behavior. While SMT also outperforms MILP in speed, its timeout rate scales unfovorably with longer horizons. These findings show that solver paradigm selections significantly affects real-time tractability in combinatorial MPSC-based airspace management.
\end{abstract}

\section{INTRODUCTION}

The growing deployment of Unmanned Aerial Vehicles (UAVs) in urban environments has intensified the demand for distributed Unmanned Aircraft System Traffic Management (UTM) architectures capable of ensuring safe operations while preserving agent autonomy and enforcing airspace constraints throughout mission execution~\cite{balazs2025decentralized}. Although UAV physical dynamics are inherently continuous, high-level coordination and operational sequencing can be abstracted into discrete-event logic. Under this abstraction, the coordination layer is modeled as a Discrete Event System (DES). In this context, Supervisory Control Theory (SCT) provides a rigorous mathematical framework to restrict system behavior, formally guaranteeing controllability, nonblockingness, and specification compliance \cite{21072}.

Since SCT typically admits a set of multiple valid behaviors rather than a unique solution, performance criteria are required to select optimal event sequences that fulfill mission objectives. To achieve this, the Model Predictive Supervisory Control (MPSC) framework \cite{loures2025adaptive} integrates SCT with Model Predictive Control \cite{Camacho2007} for multi-agent systems, associating costs with automaton states and control actions to minimize operational overhead while guaranteeing safety constraints. Recently, MPSC was applied within a hierarchical, distributed scheme for UAV traffic management \cite{loures2026mpsc}, where local predictive decisions are obtained via Mixed-Integer Linear Programming (MILP) and global supervisory specifications coordinate safe shared airspace access.

The MPSC optimization problem is inherently discrete and combinatorial, governed by state-event consistency and automaton transition enforcement. Because its constraints express logical implications, conjunctions, disjunctions, and cardinality bounds, alternative computational paradigms may exploit this structure more efficiently than traditional methods. While MILP models logical conditions through binary variables and linear constraints, handling disjunctive relationships often introduces auxiliary variables or large constants (Big-$M$ reformulations). These relaxation strengths and numerical properties affect performance, significantly impacting solver tractability. Consequently, this motivates investigating optimization formalisms that operate directly on discrete logical relations within the MPSC framework.

Among alternative formalisms, Satisfiability Modulo Theories (SMT) and Constraint Programming-Satisfiability (CP-SAT) are particularly well suited to this problem class. CP-SAT combines a Boolean satisfiability core with linear programming (LP) relaxations for bound tightening, executing a parallel portfolio of algorithms spanning the MILP, SAT, and CP domains. Indeed, recent studies have demonstrated the computational superiority of CP-SAT in combinatorial tasks \cite{cpsatlp,lennartson2024optimization}, while \cite{roselli2018smt} showed that the SMT solver Z3 \cite{de2008z3} can outperform MILP solvers such as Gurobi \cite{gurobi} in job-shop scheduling problems. These findings are directly relevant to MPSC, as both CP-SAT and SMT natively evaluate logical relations, such as implications, conjunctions, and disjunctions, that govern event admissibility and discrete-state transitions.

This work evaluates how the choice of optimization paradigm influences the hierarchical and distributed MPSC framework for UAV traffic management introduced in \cite{loures2026mpsc}. While preserving the supervisory model, prediction mechanism, operational costs, and UTM constraints from \cite{loures2026mpsc}, we implement the underlying finite-horizon decision problem using MILP, SMT with optimization extension, and CP-SAT. These formulations are benchmarked under equivalent operational conditions, evaluating solution quality, computational time, and scalability across varying prediction horizons.

\section{Preliminaries}
\subsection{Discrete Event Systems}
DESs are dynamic systems whose evolution is determined by the occurrence of events that cause state changes \cite{cassandras2007introduction}. Let $\Sigma$ be a finite set of events. A finite sequence of events from $\Sigma$ is called a string, and $\Sigma^*$ denotes the set of all possible finite strings, including the empty string $\epsilon$. A language is any subset of $\Sigma^*$, $L \subseteq \Sigma^*$.

A deterministic finite automaton (DFA) is defined as a tuple $G=(Q,\Sigma,\delta,q_0,Q_m)$, where $Q$ is the finite set of states, $\Sigma$ is the set of events, $\delta:Q\times\Sigma\rightarrow Q$ is the partial transition function, $q_0 \in Q$ is the initial state, and $Q_m \subseteq Q$ denotes the set of marked states \cite{21072}. The extended transition function $\delta:Q\times\Sigma^*\to Q$ satisfies $\delta(q,\sigma s)=q'$ when $\delta(q,\sigma)=q_1$ and $\delta(q_1,s)=q'$. The generated and marked languages are $\mathcal{L}(G)=\{s\in\Sigma^*\mid\delta(q_0,s)\in Q\}$ and $\mathcal{L}_m(G)=\{s\in\Sigma^*\mid\delta(q_0,s)\in Q_m\}$, respectively. The parallel composition of two automata $G_1||G_2$ produces a third DFA that synchronizes the behaviors of $G_1$ and $G_2$ in the common events. To assign costs to states, the deterministic finite automaton is extended to a multi-weighted automaton.

\begin{definition}[\cite{loures2025adaptive}]\label{def:weighted}
A multi-weighted automaton $G = (Q, \Sigma, \delta, q_0, Q_m, W)$ is a DFA with $W: Q \to \mathbb{R}^k$ that assigns a $k$-dimensional cost vector to each state.
\end{definition}

\subsection{Supervisory Control Theory and Scalability}
SCT aims to restrict the behavior of a DES such that formal operational specifications are satisfied \cite{21072}. For this purpose, the plant event set is partitioned into controllable $\Sigma_c$ and uncontrollable $\Sigma_u$ events, with $\Sigma=\Sigma_c\cup\Sigma_u$. Let $G$ denote the plant model and $E$ the specification automaton, yielding the desired marked behavior $K=\mathcal{L}_m(G\parallel E)$. If enforcing $K$ requires disabling any uncontrollable event, it cannot be implemented by a supervisor. In such cases, standard SCT synthesis computes the supremal admissible controllable and nonblocking sublanguage, denoted by $\sup\mathcal{C}(K, G) \subseteq K$, which is realized by a supervisor automaton, $\textbf{Sup}$.

To mitigate the state-space explosion associated with multi-agent systems, the scalable supervisory control approach based on event relabeling is adopted \cite{liu2019scalable}. Instead of synthesizing a monolithic supervisor over the synchronous composition of the entire system, a generic supervisor is obtained from a representative agent model and replicated across all agents. Let $\textbf{Sup}$ denote the generic supervisor synthesized. For a multi-agent system $\mathcal{A}=\{A_1,\ldots,A_n\}$, this supervisory structure is instantiated for each agent $A_i$ via an event-relabeling function $\Psi_i:\Sigma\rightarrow\Sigma_i$, which maps each generic event $\sigma\in\Sigma$ to an agent-specific counterpart $\Psi_i(\sigma)$. The resulting local supervisor for agent $A_i$ is denoted by $\textbf{Sup}_i$, operating over the localized alphabet $\Sigma_i=\Psi_i(\Sigma).$

\subsection{Model Predictive Supervisory Control}

The synthesized supervisor enforces the specifications while guaranteeing controllability and nonblockingness. Because it generally allows multiple event sequences, the supervisor is endowed with state and transition costs, yielding a multi-weighted automaton. 
At each decision step, a depth-H reachable subautomaton is extracted from the current supervisor state. An optimization problem is then formulated over this finite subautomaton to select the admissible event sequence that minimizes the performance criterion. In accordance with the receding-horizon principle \cite{Camacho2007}, only the first controllable event of the optimal sequence is executed. Upon observing the subsequent state transition, the prediction horizon is shifted and the optimization process repeats.

\section{Problem Formulation}

Consider a fleet of UAVs, denoted by $\mathcal{U}=\{U_1,\ldots,U_n\}$, operating within a shared airspace modeled as a directed graph $\mathcal{G}=(\mathcal{V},\mathcal{E})$. The vertex set $\mathcal{V}$ defines operational points of interest, such as vertiports, suppliers, clients, charging stations, and intermediate waypoints, while the edge set $\mathcal{E}$ represents directed flight corridors connecting admissible locations $(v_i,v_j)\in\mathcal{E}$. Each UAV $U_k \in \mathcal{U}$ is tasked with an individual mission consisting of an ordered sequence of operations, including collecting a package at a supplier, delivering it to a client, and returning to a vertiport. Operating concurrently, the vehicles must negotiate and share constrained airspace resources throughout execution.


The coordination problem consists of determining the state-event sequence of each UAV such that all assigned missions are completed while satisfying the operational and safety requirements enforced by the supervisory and UTM layers. In the baseline MPSC framework \cite{loures2026mpsc}, this finite-horizon decision problem was originally cast as a MILP. Although MILP captures logical dependencies via binary variables and linear constraints, fundamental Boolean operators, such as conjunctions, disjunctions, implications, and equivalences, cannot be evaluated directly, often requiring auxiliary variables, big-M reformulations, and additional bounding constraints. Given the inherently discrete and logical structure of MPSC, alternative computational paradigms that reason natively over Boolean and constraint logic can mitigate these reformulation overhead, potentially accelerating solve times while preserving the same admissible behavior and optimization functions.
\section{Methodology}


This section presents the mathematical formulation of the finite-horizon MPSC optimization problem across the evaluated computational paradigms.

\subsection{DES Models for the UAV and UTM Layers}

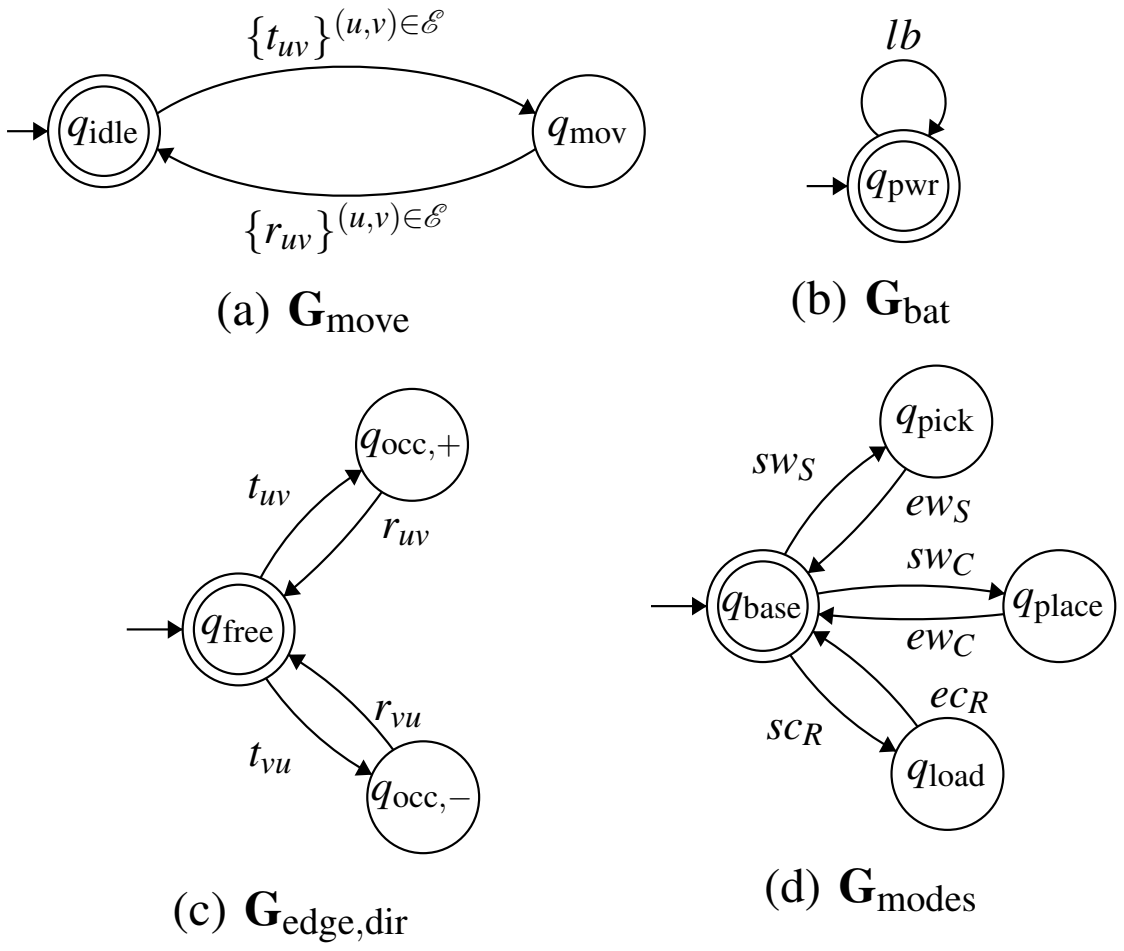
\begin{figure}[!htbp]
\centering
\resizebox{1.25\columnwidth}{!}{%
\large
\hspace{-20mm}
\setlength{\tabcolsep}{6pt}
\renewcommand{\arraystretch}{1.0}

\begin{tabular}{@{}>{\centering\arraybackslash}m{0.46\textwidth}@{\hspace{-0.25\textwidth}}>{\centering\arraybackslash}m{0.46\textwidth}@{}}

\subfloat[$\mathbf{G_{\mathrm{move}}}$]{
\begin{minipage}{\linewidth}
\centering
\begin{tikzpicture}[
    scale=0.12,
    baseline=(current bounding box.center),
    every node/.style={font=\footnotesize}
]
\tikzstyle{every node}+=[inner sep=0pt]

\coordinate (q1) at (12,-16);
\coordinate (q2) at (38,-16);

\draw [black] (q1) circle (3);
\draw [black] (q1) circle (2.4);
\node at (q1) {$q_{\mathrm{idle}}$};

\draw [black] (q2) circle (3);
\node at (q2) {$q_{\mathrm{mov}}$};

\draw [black] (6.8,-16) -- (9,-16);
\fill [black] (9,-16) -- (8.2,-15.5) -- (8.2,-16.5);


\draw [black]
    (14.85,-15.05)
    .. controls (20,-11.7) and (30,-11.7) ..
    (35.15,-15.05);

\fill [black]
    (35.15,-15.05)
    -- (34.22,-15.12)
    -- (34.72,-14.25);

\node at (25,-10.8)
{${\{t_{uv}\}^{(u,v)\in\mathcal{E}}}$};


\draw [black]
    (35.15,-16.95)
    .. controls (30,-20.3) and (20,-20.3) ..
    (14.85,-16.95);

\fill [black]
    (14.85,-16.95)
    -- (15.78,-16.88)
    -- (15.28,-17.75);

\node at (25,-21.2)
{${\{r_{uv}\}^{(u,v)\in\mathcal{E}}}$};

\end{tikzpicture}
\end{minipage}
}
&
\subfloat[$\mathbf{G_{\mathrm{bat}}}$]{
\begin{tikzpicture}[scale=0.12,baseline=(current bounding box.center),every node/.style={font=\footnotesize}]
\tikzstyle{every node}+=[inner sep=0pt]

\coordinate (q1) at (18,-16);

\draw [black] (q1) circle (3);
\draw [black] (q1) circle (2.4);
\node at (q1) {$q_{\mathrm{pwr}}$};

\draw [black] (12.8,-16) -- (15,-16);
\fill [black] (15,-16) -- (14.2,-15.5) -- (14.2,-16.5);

\draw [black] (16.677,-13.32) arc (234:-54:2.25);
\draw (18,-8.75) node [above] {${lb}$};
\fill [black] (19.323,-13.32) -- (20.203,-12.97) -- (19.393,-12.38);

\end{tikzpicture}
}
\\
\vspace{.3cm}
\subfloat[$\mathbf{G_{\mathrm{edge,dir}}}$]{
\begin{tikzpicture}[scale=0.12,baseline=(current bounding box.center),every node/.style={font=\footnotesize}]
\tikzstyle{every node}+=[inner sep=0pt]

\draw [black] (13.4,-17.2) circle (3);
\draw [black] (13.4,-17.2) circle (2.4);
\draw (13.4,-17.2) node {$q_{\mathrm{free}}$};

\draw [black] (22.7,-7.3) circle (3);
\draw (22.7,-7.3) node {$q_{\mathrm{occ},+}$};

\draw [black] (23.3,-26.2) circle (3);
\draw (23.3,-26.2) node {$q_{\mathrm{occ},-}$};

\draw [black] (7.4,-17.2) -- (10.4,-17.2);
\fill [black] (10.4,-17.2) -- (9.6,-16.7) -- (9.6,-17.7);

\draw [black] (14.571,-14.443) arc (151.50918:122.07064:15.666);
\fill [black] (20.02,-8.64) -- (19.08,-8.64) -- (19.61,-9.49);
\draw (16.39,-9.72) node [left] {${t_{uv}}$};

\draw [black] (21.082,-9.824) arc (-35.61924:-50.80094:29.096);
\fill [black] (15.82,-15.43) -- (16.75,-15.31) -- (16.12,-14.53);
\draw (21,-12) node [right] {${r_{uv}}$};

\draw [black] (20.558,-24.992) arc (-118.93092:-145.61645:16.676);
\fill [black] (20.56,-24.99) -- (20.1,-24.17) -- (19.62,-25.04);
\draw (15.18,-23.22) node [below] {${t_{vu}}$};

\draw [black] (16.075,-18.553) arc (58.82193:36.63069:19.75);
\fill [black] (16.07,-18.55) -- (16.5,-19.39) -- (17.02,-18.54);
\draw (22,-22.5) node [above] {${r_{vu}}$};

\end{tikzpicture}
}
&
\subfloat[$\mathbf{G_{\mathrm{modes}}}$]{
\begin{tikzpicture}[scale=0.12,baseline=(current bounding box.center),every node/.style={font=\footnotesize}]
\tikzstyle{every node}+=[inner sep=0pt]

\draw [black] (13.4,-17.2) circle (3);
\draw [black] (13.4,-17.2) circle (2.4);
\draw (13.4,-17.2) node {$q_{\mathrm{base}}$};

\draw [black] (29.3,-17.2) circle (3);
\draw (29.3,-17.2) node {$q_{\mathrm{place}}$};

\draw [black] (22.7,-7.3) circle (3);
\draw (22.7,-7.3) node {$q_{\mathrm{pick}}$};

\draw [black] (23.3,-26.2) circle (3);
\draw (23.3,-26.2) node {$q_{\mathrm{load}}$};

\draw [black] (7.4,-17.2) -- (10.4,-17.2);
\fill [black] (10.4,-17.2) -- (9.6,-16.7) -- (9.6,-17.7);

\draw [black] (14.571,-14.443) arc (151.50918:122.07064:15.666);
\fill [black] (20.02,-8.64) -- (19.08,-8.64) -- (19.61,-9.49);
\draw (16.39,-9.72) node [left] {${sw_S}$};

\draw [black] (21.082,-9.824) arc (-35.61924:-50.80094:29.096);
\fill [black] (15.82,-15.43) -- (16.75,-15.31) -- (16.12,-14.53);
\draw (21,-12) node [right] {${ew_S}$};

\draw [black] (16.323,-16.532) arc (99.92622:80.07378:29.161);
\fill [black] (26.38,-16.53) -- (25.67,-15.9) -- (25.5,-16.89);
\draw (23,-15.6) node [above] {${sw_C}$};

\draw [black] (26.331,-17.629) arc (-83.67507:-96.32493:45.217);
\fill [black] (16.37,-17.63) -- (17.11,-18.21) -- (17.22,-17.22);
\draw (23,-18.4) node [below] {${ew_C}$};

\draw [black] (20.558,-24.992) arc (-118.93092:-145.61645:16.676);
\fill [black] (20.56,-24.99) -- (20.1,-24.17) -- (19.62,-25.04);
\draw (15.18,-23.22) node [below] {${sc_R}$};

\draw [black] (16.075,-18.553) arc (58.82193:36.63069:19.75);
\fill [black] (16.07,-18.55) -- (16.5,-19.39) -- (17.02,-18.54);
\draw (24,-23) node [above] {${ec_R}$};

\end{tikzpicture}
}
\\
\end{tabular}
}
\caption{Generic UAV subplants: (a) movement; (b) directional edge usage; (c) operational modes (pickup, delivery, charging); (d) battery monitoring.}
\label{fig:uav_automata}
\end{figure}

The event alphabet is derived from the airspace navigation graph $\mathcal{G}=(\mathcal{V},\mathcal{E})$. For each directed corridor$(u,v)\in\mathcal{E}$, $t_{uv}$ and $r_{uv}$ denote controllable traversal initiation and uncontrollable completion, respectively. Service events at supplier $S$ and client $C$ are initiated and concluded by the event pairs $(sw_S, ew_S)$ and $(sw_C, ew_C)$, while charging events at station $R$ are delineated by $(sc_R, ec_R$). In addition, the uncontrollable event $lb \in \Sigma_u$ denotes low-battery condition. The behavior of a UAV is modeled through the plants, shown in Fig. \ref{fig:uav_automata}, which describe motion across the airspace (Fig.~\ref{fig:uav_automata}(a)), corridor directionality (Fig.~\ref{fig:uav_automata}(c)), operational service stages (Fig.~\ref{fig:uav_automata}(d)), and battery usage (Fig.~\ref{fig:uav_automata}(b)).

\begin{figure}[!htbp]
\centering

\setlength{\tabcolsep}{2pt}

\begin{tabular}{@{}c@{\hspace{-4mm}}c@{}}


\subfloat[$\mathbf{E_{\mathrm{map}}}$]{%
\resizebox{0.54\columnwidth}{!}{%
\begin{tikzpicture}[
    scale=0.12,
    baseline=(current bounding box.center),
    every node/.style={font=\footnotesize}
]
\tikzstyle{every node}+=[inner sep=0pt]


\coordinate (d1) at (12,-10);
\coordinate (w1) at (27,-10);
\coordinate (tc) at (42,-10);

\coordinate (s1) at (12,-25);
\coordinate (wN) at (27,-25);
\coordinate (ts) at (42,-25);

\draw [black] (d1) circle (3);
\draw [black] (d1) circle (2.4);
\node at (d1) {$q_{d_1}$};

\draw [black] (w1) circle (3);
\node at (w1) {$q_{w_1}$};

\draw [black] (tc) circle (3);
\node at (tc) {$q_{t_1^{c}}$};

\draw [black] (s1) circle (3);
\node at (s1) {$q_{s_1}$};

\draw [black] (wN) circle (3);
\node at (wN) {$q_{w_{|\mathcal{W}|}}$};

\draw [black] (ts) circle (3);
\node at (ts) {$q_{t_1^{s}}$};

\node[font=\footnotesize] at (27,-17.5) {$\vdots$};


\draw [black] (6.8,-10) -- (9,-10);

\fill [black]
    (9,-10)
    -- (8.2,-9.5)
    -- (8.2,-10.5);


\draw [black]
    (14.85,-9.05)
    .. controls (18,-7.7) and (21,-7.7) ..
    (24.15,-9.05);

\fill [black]
    (24.15,-9.05)
    -- (23.22,-9.12)
    -- (23.72,-8.25);

\node[font=\footnotesize] at (19.5,-6.5)
    {$t_{uv}$};

\draw [black]
    (24.15,-10.95)
    .. controls (21,-12.3) and (18,-12.3) ..
    (14.85,-10.95);

\fill [black]
    (14.85,-10.95)
    -- (15.78,-10.88)
    -- (15.28,-11.75);

\node[font=\footnotesize] at (19.5,-13.5)
    {$t_{vu}$};


\draw [black]
    (29.85,-9.05)
    .. controls (33,-7.7) and (36,-7.7) ..
    (39.15,-9.05);

\fill [black]
    (39.15,-9.05)
    -- (38.22,-9.12)
    -- (38.72,-8.25);

\node[font=\footnotesize] at (34.5,-6.5)
    {$t_{uv}$};

\draw [black]
    (39.15,-10.95)
    .. controls (36,-12.3) and (33,-12.3) ..
    (29.85,-10.95);

\fill [black]
    (29.85,-10.95)
    -- (30.78,-10.88)
    -- (30.28,-11.75);

\node[font=\footnotesize] at (34.5,-13.5)
    {$t_{vu}$};


\draw [black]
    (14.85,-24.05)
    .. controls (18,-22.7) and (21,-22.7) ..
    (24.15,-24.05);

\fill [black]
    (24.15,-24.05)
    -- (23.22,-24.12)
    -- (23.72,-23.25);

\node[font=\footnotesize] at (19.5,-21.5)
    {$t_{vu}$};

\draw [black]
    (24.15,-25.95)
    .. controls (21,-27.3) and (18,-27.3) ..
    (14.85,-25.95);

\fill [black]
    (14.85,-25.95)
    -- (15.78,-25.88)
    -- (15.28,-26.75);

\node[font=\footnotesize] at (19.5,-28.5)
    {$t_{uv}$};


\draw [black]
    (29.85,-24.05)
    .. controls (33,-22.7) and (36,-22.7) ..
    (39.15,-24.05);

\fill [black]
    (39.15,-24.05)
    -- (38.22,-24.12)
    -- (38.72,-23.25);

\node[font=\footnotesize] at (34.5,-21.5)
    {$t_{uv}$};

\draw [black]
    (39.15,-25.95)
    .. controls (36,-27.3) and (33,-27.3) ..
    (29.85,-25.95);

\fill [black]
    (29.85,-25.95)
    -- (30.78,-25.88)
    -- (30.28,-26.75);

\node[font=\footnotesize] at (34.5,-28.5)
    {$t_{vu}$};


\draw [black,dashed]
    (28,-12.8)
    .. controls (30,-16) and (30,-19) ..
    (28,-22.2);

\fill [black]
    (28,-22.2)
    -- (28.80,-21.76)
    -- (28.04,-21.28);

\node[font=\footnotesize,fill=white] at (33.5,-17.5)
    {$t_{uv},\ldots$};

\draw [black,dashed]
    (26,-22.2)
    .. controls (24,-19) and (24,-16) ..
    (26,-12.8);

\fill [black]
    (26,-12.8)
    -- (25.96,-13.72)
    -- (25.19,-13.24);

\node[font=\footnotesize,fill=white] at (21,-17.5)
    {$t_{vu},\ldots$};

\end{tikzpicture}%
}%
}

&

\raisebox{8mm}{%
\begin{tabular}{c}

\hspace*{5mm}

\subfloat[$\mathbf{E_{\mathrm{bat}}}$]{%
\resizebox{0.32\columnwidth}{!}{%
\begin{tikzpicture}[
    scale=0.12,
    baseline=(current bounding box.center),
    every node/.style={font=\footnotesize}
]
\tikzstyle{every node}+=[inner sep=0pt]


\coordinate (ok)  at (0,-10);
\coordinate (low) at (16,-10);

\draw [black] (ok) circle (3);
\draw [black] (ok) circle (2.4);
\node at (ok) {\footnotesize $q_{\mathrm{OK}}$};

\draw [black] (low) circle (3);
\node at (low) {\footnotesize $q_{\mathrm{LOW}}$};


\draw [black] (-5.2,-10) -- (-3,-10);

\fill [black]
    (-3,-10)
    -- (-3.8,-9.5)
    -- (-3.8,-10.5);


\draw [black]
    (2.85,-9.05)
    .. controls (6,-6.7) and (10,-6.7) ..
    (13.15,-9.05);

\fill [black]
    (13.15,-9.05)
    -- (12.22,-9.12)
    -- (12.72,-8.25);

\node[font=\footnotesize] at (8,-5.8)
    {$lb$};


\draw [black]
    (13.15,-10.95)
    .. controls (10,-13.3) and (6,-13.3) ..
    (2.85,-10.95);

\fill [black]
    (2.85,-10.95)
    -- (3.78,-10.88)
    -- (3.28,-11.75);

\node[font=\footnotesize] at (8,-14.2)
    {$ec_R$};


\draw [black]
    (14.677,-7.32)
    arc (234:-54:2.25);

\fill [black]
    (17.323,-7.32)
    -- (18.203,-6.97)
    -- (17.393,-6.38);

\node[font=\footnotesize] at (16,-2.0)
    {$lb$};

\end{tikzpicture}%
}%
}

\\[10mm]

\hspace{2mm}
\subfloat[$\mathbf{E_{\mathrm{loc},v}}$]{%
\resizebox{0.43\columnwidth}{!}{%
\begin{tikzpicture}[
    scale=0.12,
    baseline=(current bounding box.center),
    every node/.style={font=\footnotesize}
]
\tikzstyle{every node}+=[inner sep=0pt]

\coordinate (outv) at (12,-10);
\coordinate (inv)  at (32,-10);

\draw [black] (outv) circle (3);
\draw [black] (outv) circle (2.4);
\node at (outv) {$q_{\mathrm{out},v}$};

\draw [black] (inv) circle (3);
\node at (inv) {$q_{\mathrm{in},v}$};

\draw [black] (6.8,-10) -- (9,-10);
\fill [black] (9,-10) -- (8.2,-9.5) -- (8.2,-10.5);

\draw [black]
    (14.85,-9.05)
    .. controls (19,-7.3) and (25,-7.3) ..
    (29.15,-9.05);

\fill [black]
    (29.15,-9.05)
    -- (28.22,-9.12)
    -- (28.72,-8.25);

\node[font=\footnotesize] at (22,-5.2)
    {$\{r_{uv}\}^{(u,v)\in\mathcal{E}_{v}^{\mathrm{in}}}$};

\draw [black]
    (29.15,-10.95)
    .. controls (25,-12.7) and (19,-12.7) ..
    (14.85,-10.95);

\fill [black]
    (14.85,-10.95)
    -- (15.78,-10.88)
    -- (15.28,-11.75);

\node[font=\footnotesize] at (22,-15.0)
    {$\{t_{uv}\}^{(u,v)\in\mathcal{E}_{v}^{\mathrm{out}}}$};

\draw [black]
    (30.677,-7.32)
    arc (234:-54:2.25);

\fill [black]
    (33.323,-7.32)
    -- (34.203,-6.97)
    -- (33.393,-6.38);

\node[font=\footnotesize] at (32,-1.0)
    {$\{sw_S,sw_C,sc_R\}$};

\end{tikzpicture}%
}%
}

\end{tabular}
}

\\[-8mm]


\subfloat[$\mathbf{E_{\mathrm{WF}}}$]{%
\resizebox{0.54\columnwidth}{!}{%
\begin{tikzpicture}[
    scale=0.12,
    baseline=(current bounding box.center),
    every node/.style={font=\footnotesize}
]
\tikzstyle{every node}+=[inner sep=0pt]


\coordinate (base)  at (12,-10);
\coordinate (pick)  at (27,-10);
\coordinate (place) at (42,-10);

\draw [black] (base) circle (3);
\draw [black] (base) circle (2.4);
\node at (base) {$q_{\mathrm{base}}$};

\draw [black] (pick) circle (3);
\node at (pick) {$q_{\mathrm{pick}}$};

\draw [black] (place) circle (3);
\node at (place) {$q_{\mathrm{place}}$};


\draw [black]
    (6.8,-10) -- (9,-10);

\fill [black]
    (9,-10)
    -- (8.2,-9.5)
    -- (8.2,-10.5);


\draw [black]
    (14.85,-9.15)
    .. controls (17.8,-7.8) and (21.2,-7.8) ..
    (24.15,-9.15);

\fill [black]
    (24.15,-9.15)
    -- (23.22,-9.22)
    -- (23.72,-8.35);

\node[font=\footnotesize] at (19.5,-7.0)
    {$sw_S$};


\draw [black]
    (29.85,-9.15)
    .. controls (32.8,-7.8) and (36.2,-7.8) ..
    (39.15,-9.15);

\fill [black]
    (39.15,-9.15)
    -- (38.22,-9.22)
    -- (38.72,-8.35);

\node[font=\footnotesize] at (34.5,-7.0)
    {$sw_C$};


\draw [black]
    (39.15,-10.85)
    .. controls (34,-15.0) and (20,-15.0) ..
    (14.85,-10.85);

\fill [black]
    (14.85,-10.85)
    -- (15.78,-10.78)
    -- (15.28,-11.65);

\node[font=\footnotesize] at (27,-16.0)
    {$\{t_{uV}\}^{(u,V)\in\mathcal{E}}$};

\end{tikzpicture}%
}%
}

&
{} \\

\end{tabular}

\caption{Generic UAV specification automata:
(a) map specification;
(b) battery specification;
(c) location-service specification;
(d) workflow specification.}

\label{fig:uav_specifications}

\end{figure}
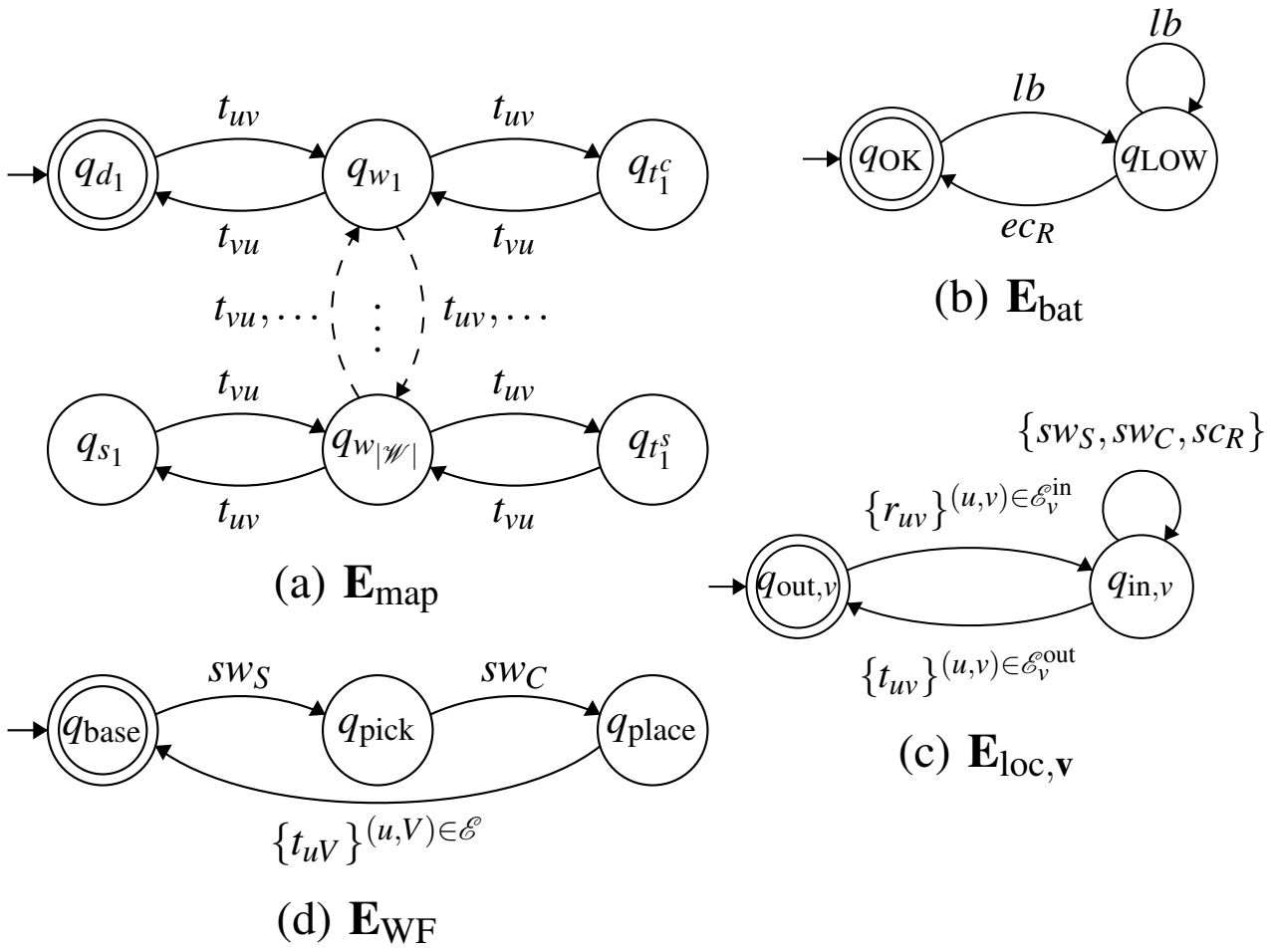

To guarantee safe and consistent operation, supervisory specifications restrict plant behavior (Fig.~\ref{fig:uav_specifications}) by enforcing: (i) motion exclusively along connected corridors (Fig.~\ref{fig:uav_specifications}(a)); (ii)  mandatory recharging upon low-battery detection  (Fig.~\ref{fig:uav_specifications}(b)); (iii) task execution strictly at designated locations (Fig.~\ref{fig:uav_specifications}(c)); and (iv) strict sequential progression through mission workflow stages (Fig.~\ref{fig:uav_specifications}(d)).

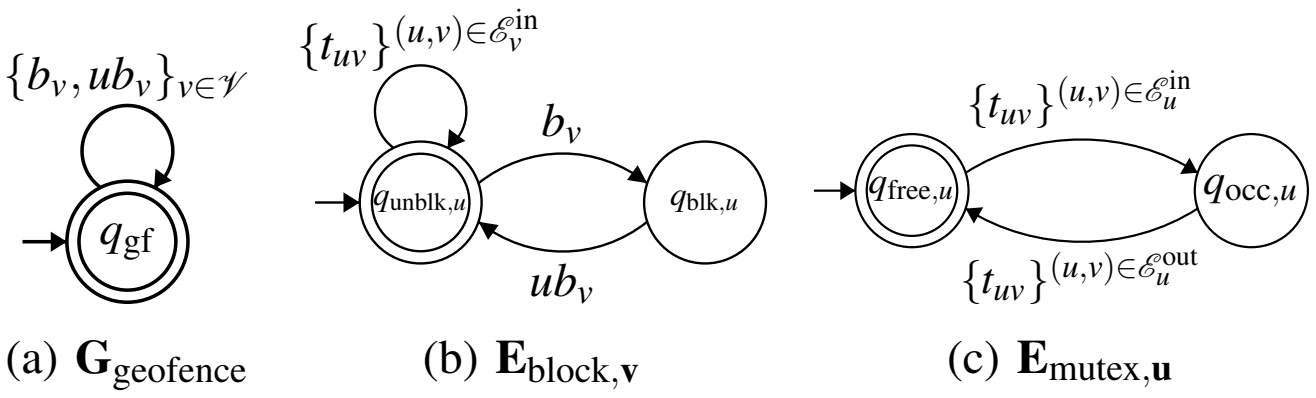
\begin{figure}[!htbp]
\centering

\subfloat[$\mathbf{G_{\mathrm{geofence}}}$]{%
\resizebox{0.19\columnwidth}{!}{%
\begin{tikzpicture}[
    scale=0.12,
    line width=0.6pt,
    baseline=(current bounding box.center),
    every node/.style={inner sep=0pt}
]

\coordinate (gf) at (0,-12);
\draw (gf) circle (3);
\draw (gf) circle (2.4);
\node[font=\footnotesize] at (gf) {\footnotesize $q_{\mathrm{gf}}$};

\draw (-5.2,-12) -- (-3.0,-12);
\fill (-3.0,-12) -- (-3.8,-11.5) -- (-3.8,-12.5);

\draw (-1.323,-9.32) arc (234:-54:2.25);
\fill (1.323,-9.32) -- (2.203,-8.97) -- (1.393,-8.38);

\node[anchor=south, font=\footnotesize] at (0,-5.1)
    {$\{b_v,ub_v\}_{v\in\mathcal{V}}$};

\end{tikzpicture}%
}%
}
\hfill
\subfloat[$\mathbf{E_{\mathrm{block},v}}$]{%
\resizebox{0.36\columnwidth}{!}{%
\begin{tikzpicture}[
    scale=0.12,
    baseline=(current bounding box.center),
    every node/.style={font=\footnotesize}
]
\tikzstyle{every node}+=[inner sep=0pt]

\coordinate (unblk) at (0,-12);
\coordinate (blk)   at (14,-12);

\draw[black] (unblk) circle (3);
\draw[black] (unblk) circle (2.4);
\node at (unblk) {\scalebox{0.7}{$q_{\mathrm{unblk},u}$}};

\draw[black] (blk) circle (3);
\node at (blk) {\scalebox{.7}{$q_{\mathrm{blk},u}$}}; 

\draw[black] (-5.2,-12) -- (-3.0,-12);
\fill[black] (-3.0,-12) -- (-3.8,-11.5) -- (-3.8,-12.5);

\draw[black] (2.85,-11.05) .. controls (5.3,-9.1) and (8.7,-9.1) .. (11.15,-11.05);
\fill[black] (11.15,-11.05) -- (10.16,-10.89) -- (10.68,-10.16);
\node at (7,-8.1) {\footnotesize $b_v$};

\draw[black] (11.15,-12.95) .. controls (8.7,-14.9) and (5.3,-14.9) .. (2.85,-12.95);
\fill[black] (2.85,-12.95) -- (3.32,-13.84) -- (3.84,-13.11);
\node at (7,-16.00) {\footnotesize $ub_v$};

\draw[black] (-1.323,-9.32) arc (234:-54:2.25);
\fill[black] (1.323,-9.32) -- (2.203,-8.97) -- (1.393,-8.38);
\node[align=center] at (0,-4.0) {\footnotesize $\{t_{uv}\}^{(u,v)\in\mathcal{E}_{v}^{\mathrm{in}}}$};

\end{tikzpicture}%
}%
}
\hfill
\subfloat[$\mathbf{E_{\mathrm{mutex},u}}$]{%
\resizebox{0.38\columnwidth}{!}{%
\begin{tikzpicture}[
    scale=0.12,
    baseline=(current bounding box.center),
    every node/.style={font=\footnotesize}
]
\tikzstyle{every node}+=[inner sep=0pt]

\coordinate (free) at (0,-12);
\coordinate (occ)  at (18,-12);

\draw[black] (free) circle (3);
\draw[black] (free) circle (2.4);
\node at (free) {\scalebox{0.85}{$q_{\mathrm{free},u}$}};

\draw[black] (occ) circle (3);
\node at (occ) {\scalebox{1.0}{$q_{\mathrm{occ},u}$}};

\draw[black] (-5.2,-12) -- (-3.0,-12);
\fill[black] (-3.0,-12) -- (-3.8,-11.5) -- (-3.8,-12.5);

\draw[black] (2.85,-11.05) .. controls (6.5,-8.7) and (11.5,-8.7) .. (15.15,-11.05);
\fill[black] (15.15,-11.05) -- (14.22,-11.12) -- (14.72,-10.25);
\node[align=center] at (9,-7.15) {\scalebox{1.0}{$\{t_{uv}\}^{(u,v)\in\mathcal{E}_{u}^{\mathrm{in}}}$}};

\draw[black] (15.15,-12.95) .. controls (11.5,-15.3) and (6.5,-15.3) .. (2.85,-12.95);
\fill[black] (2.85,-12.95) -- (3.78,-12.88) -- (3.28,-13.75);
\node[align=center] at (9,-16.55) {\scalebox{1.0}{$\{t_{uv}\}^{(u,v)\in\mathcal{E}_{u}^{\mathrm{out}}}$}};

\end{tikzpicture}%
}%
}

\caption{Generic UTM automata: (a) geofencing plant; (b) vertex-blocking specification for an arbitrary vertex $u\in\mathcal{V}$; (c) vertex-mutual-exclusion specification for an arbitrary vertex $u\in\mathcal{V}$.}
\label{fig:utm_automata}

\end{figure}

The UTM layer coordinates the fleet by monitoring shared airspace resources and evaluating operational conditions to dynamically disable events that could compromise safety. The underlying UTM model integrates the navigation topology (Fig.~\ref{fig:uav_specifications}(a)) to enforce connectivity, the directed-edge plant (Fig~\ref{fig:uav_automata}(c)) to monitor corridor occupancy and transit direction, and the geofencing plant (Fig.~\ref{fig:utm_automata}(a)) to capture vertex blocking and release triggered by external conditions. These system behaviors are constrained by two key specifications: vertex blocking (Fig.~\ref{fig:utm_automata}(b)), which denies access to unavailable locations according to vertex type, and mutual-exclusion (Fig.~\ref{fig:utm_automata}(c)), which prevents simultaneous occupancy of restricted vertices by multiple UAVs. Based on these models, the UTM layer determines the set of prohibited events $\mathcal{P}$ and communicates it to the fleet.
%
%

\subsection{Finite-Horizon MPSC Optimization Problem}

Consider the template supervisor $\textbf{Sup}=(Q,\Sigma,\delta,q_{0},Q_{m})$ modeling the closed-loop behavior of an individual UAV, extended to a multi-weighted automaton via weighting function $W: Q \to \mathbb{R}^k$ defined in~\eqref{def:weighted}. At each discrete decision step $k$, a reachable sub-automaton of prediction depth $H$ rooted at the current supervisor state $q_k \in Q$ is constructed via Breadth-First Search (BFS) \cite{bundy1984breadth}. Let $\mathcal{R}_h \subseteq Q$ denote the set of states reachable at prediction step $h \in \{0, \dots, H\}$, with $\mathcal{R}_0 = \{q_k\}$. Operating under this receding-horizon scheme, the local optimization problem determines an optimal sequence of states and events over this sub-automaton that minimizes the cumulative objective function subject to the prohibited-event constraints $\mathcal{P}_i(k)$ imposed by the UTM layer.
\subsection{Optimization Paradigms}

The same finite-horizon MPSC optimization problem is formulated and solved under three distinct paradigms: MILP, SMT, and CP-SAT. All approaches operate over the same reachable sub-automaton, prediction horizon $H$, state costs, objective function, and prohibited-event set, thereby guaranteeing that each solver addresses the same underlying decision problem.

The fundamental distinction among these paradigms lies in how the discrete logical relations of the MPSC problem are represented computationally. In MILP, logical conditions must be mapped into linear inequalities over binary variables, often necessitating auxiliary variables, big-$M$ relaxations, and additional bounding constraints. In contrast, SMT and CP-SAT natively express implications, conjunctions, disjunctions, equivalences, and cardinality bounds at the Boolean level, eliminating the overhead of deriving and tuning linear reformulations for each logical constraint.

To incorporate the automaton dynamics into these three formulations, the following tuple representation is used:
\begin{equation}
\mathcal{T}
=
\{(s,i,s')\in Q\times\Sigma\times Q
\mid \delta(s,i)=s'\}.
\label{eq:transition_relation}
\end{equation}

For each state $s\in Q$, let $\mathcal{B}(s)\subseteq\Sigma$ denote the set of events enabled at $s$, 
\begin{equation}
    \mathcal{B}(s)=\{i\in\Sigma \mid \delta(s,i)\text{ is defined}\}
\end{equation}

Let $x_{t,s}\in\{0,1\}$ indicate whether state $s \in \mathcal{R}_t$ is active at prediction step $t$, and let $u_{t,i}\in\{0,1\}$ indicate whether event $i$ is executed at step $t$. Accordingly, the finite-horizon performance index is defined as
\begin{align}
J ={}&
\alpha_{S}
\sum_{t=0}^{H-1}
\mathbf{w}^{\mathsf{T}} x_{t,s}
-
\beta_{I}
\sum_{i \in \mathcal{I}}
\sum_{t=0}^{H-1}
(H-t)u_{t,i}\GR{,}
\label{eq:funcao_objetivo}
\end{align}
where $\alpha_S\geq 0$ penalizes accumulated state costs, $\beta_I\geq 0$ weights the incentive for events of interest, the discount factor $(H-t)$ prioritizes earlier occurrences within the prediction window, and $\mathbf{w}$ is the aggregated operational cost in state $x_{t,s}$. Consequently, the optimal control problem is posed as follows
\begin{subequations}
\begin{align}
 \min & \quad J, \nonumber\\
\text{subject to}& \notag \\
x_{0, q_k} & = 1, 
\label{eq:cp_estado_inicial}
\\
\sum_{s \in \mathcal{R}_t} x_{t,s} & = 1, \; x_{t,s}  \in \{0, 1\},\; \forall t \in \mathbb{I}_{0:H-1},
\label{eq:cp_estado_unico}
\\
\sum_{i \in \Sigma} u_{t,i} &= 1, \;u_{t,i} \in \{0, 1\}\;\forall t \in \mathbb{I}_{0:H-1},
\label{eq:cp_evento_unico}
\\
 u_{t,i} &\implies \bigvee_{\substack{s \in \mathcal{R}_t \\ i \in \mathcal{B}(s)}} x_{t,s}, \forall t \in \mathbb{I}_{0:H-1},\ \forall i \in \Sigma,
\label{eq:cp_habilitado}
\\
x_{t+1, s'} & \iff \bigvee_{(s, i, s') \in \mathcal{T}} (x_{t,s} \land u_{t,i}), \forall t \in \mathbb{I}_{0:H-1},\ \forall s' \in \mathcal{R}_{t+1},
\label{eq:cp_dinamica}
\\
u_{t,i} & = 0,  \;i \in \mathcal{P},\; \forall t \in \mathbb{I}_{0:H-1}.
\label{eq:cp_proibidos}
\end{align}
\end{subequations}
%
Constraint \eqref{eq:cp_estado_inicial} fixes the beginning of the prediction state at
the current supervisor state $q_k$. Constraints \eqref{eq:cp_estado_unico} and \eqref{eq:cp_evento_unico} ensure state and event uniqueness, respectively, requiring at most one state and one event to be active at each prediction step. Constraint \eqref{eq:cp_habilitado} restricts event selection to those actively enabled at the current state, while \eqref{eq:cp_dinamica} governs the discrete-event evolution according to the transition relation $\mathcal{T}$. Finally, \eqref{eq:cp_proibidos} disallows any event contained in the prohibited set $\mathcal{P}$, which is updated by the UTM layer to avoid conflicts, blocking, geofencing violations, and unauthorized access to shared resources.

While the decision variables $x$ and $u$ are binary in the MILP model, they are represented as Boolean variables in the SMT and CP-SAT formulations. Consequently, constraints \eqref{eq:cp_estado_inicial}, \eqref{eq:cp_estado_unico}, \eqref{eq:cp_evento_unico}, and \eqref{eq:cp_proibidos} exhibit only minor representational differences: MILP expresses them through linear equalities over binary variables, whereas SMT and CP-SAT use Boolean assignments and native cardinality constraints. The main distinction arises in ~\eqref{eq:cp_habilitado} and \eqref{eq:cp_dinamica}, where implications, conjunctions, disjunctions, and logical equivalences must be handled.

To distinguish the Boolean representations from the binary variables used in MILP, let $X_{t,s}\in\mathbb{B}$ and $U_{t,i}\in\mathbb{B}$ denote, respectively, whether state $s$ is active and event $i$ is selected at
prediction step $t$, where $\mathbb{B}=\{\mathrm{false},\mathrm{true}\}$.

For constraint~\eqref{eq:cp_habilitado}, both SMT and CP-SAT represent the logic directly as a Boolean implication (or via reified disjunction in CP-SAT):
\begin{equation}
U_{t,i} \implies \bigvee_{\substack{s \in \mathcal{R}_t \\ i \in \mathcal{B}(s)}} X_{t,s}.
\end{equation}
Conversely, the MILP formulation translates this logical relationship into a linear bounding inequality over binary variables, as follows
\begin{equation}
u_{t,i} \le \sum_{\substack{s \in \mathcal{R}_t \\ i \in \mathcal{B}(s)}} x_{t,s}.
\end{equation}
The structural difference becomes even more pronounced in constraint \eqref{eq:cp_dinamica}. While SMT directly processes composite Boolean conjunctions, disjunctions, and equivalence as in~\eqref{eq:cp_dinamica}, CP-SAT represents each conjunction $X_{t,s}\land U_{t,i}$ via an auxiliary reified Boolean $Z_{t,s,e,s'}$, which is subsequently mapped to the successor state through a disjunction, as follows
\begin{equation}
X_{t+1,s'} \iff \bigvee_{(s,i,s')\in\mathcal{T}} Z_{t,s,i,s'}.
\end{equation}
In MILP, by contrast, each state-event conjunction requires an auxiliary binary variable $z_{t,s,i,s'}$ bounded by the following three linear inequalities:
\begin{equation*}
z_{t,s,i,s'} \leq x_{t,s},\quad
z_{t,s,i,s'} \leq u_{t,i},\quad
z_{t,s,i,s'} \geq x_{t,s}+u_{t,i}-1,
\end{equation*}
along with the next-state conservation equality $x_{t+1,s'} = \sum_{(s,i,s')\in\mathcal T} z_{t,s,i,s'}$. Consequently, the MILP encoding introduces an auxiliary variable and three constraints for every transition in the reachable subautomaton. This reformulation overhead inflates the model size with the number of transitions in the reachable sub-automaton, whereas SMT and CP-SAT preserve the Boolean logic directly without introducing linear relaxation penalties.


Consequently, although all three representations describe the same feasible decision problem, MILP translates the underlying discrete logic into an expanded system of algebraic constraints, whereas SMT and CP-SAT preserve that structure more explicitly at the Boolean level. In general, encoding conditional or disjunctive relations in MILP may require Big-$M$ reformulations, for which selecting tight bounding constants is nontrivial \cite{kleinert2020there} and can degrade both linear relaxation bounds and solver numerical stability. In contrast, OMT and CP-SAT state the corresponding logical implications directly without artificial scalar bounds.
\section{Case Study}
\begin{figure}[!htbp]
\centerline{\includegraphics[scale=0.12]{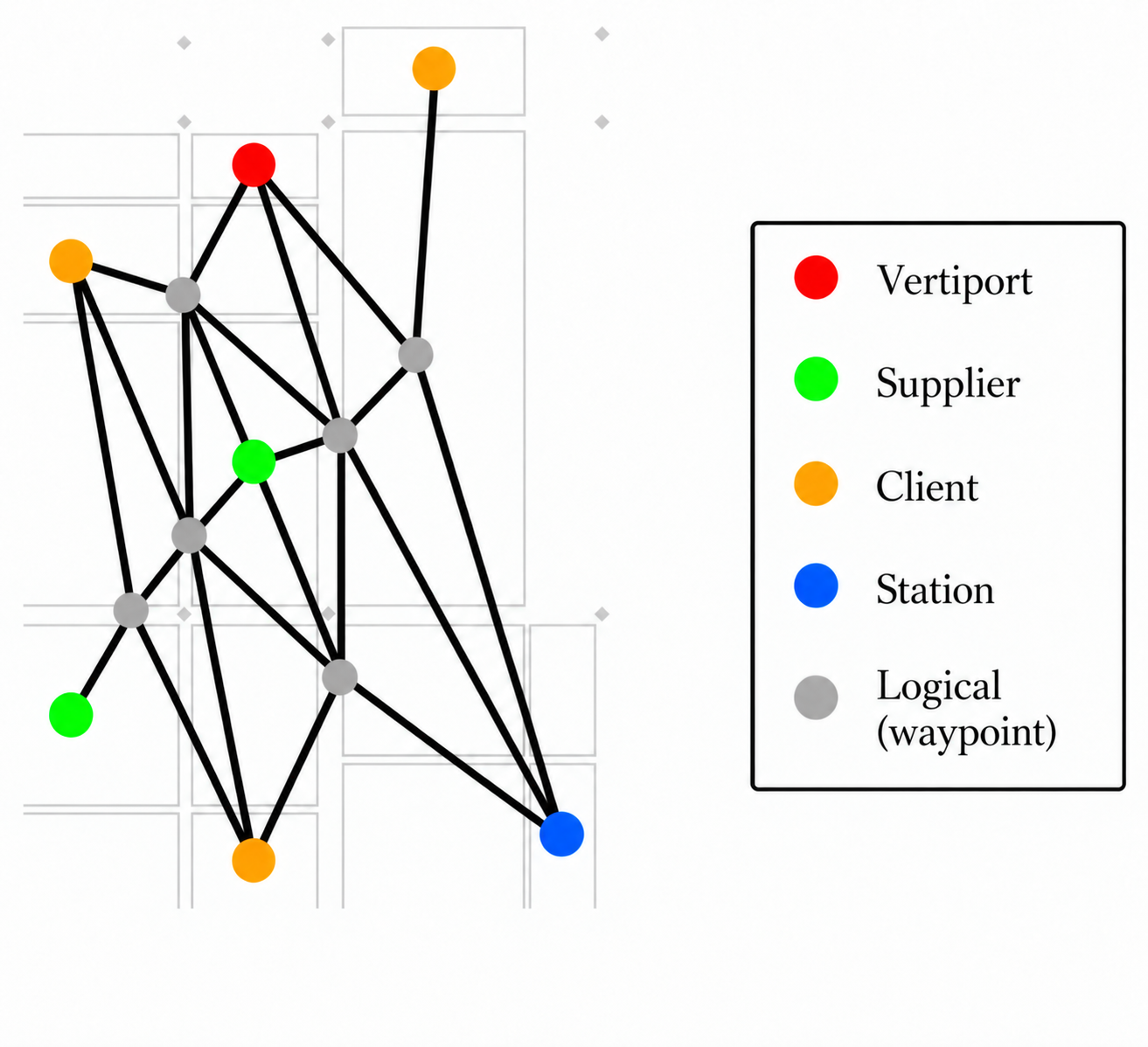}}
\caption{Scenario considered. Adapted from: \cite{loures2026mpsc}.}
\label{fig:scenario}
\end{figure}

The case study evaluates an airspace modeled as a directed graph comprising 19 nodes and 36 air corridors, incorporating one vertiport, one charging station, two suppliers, and three clients, interconnected through logical nodes (Fig.~\ref{fig:scenario}). A fleet of four UAVs operates concurrently within this environment. The operational scenario instantiates the discrete-event models and specifications detailed in Figs. \ref{fig:uav_automata}, \ref{fig:uav_specifications}, and \ref{fig:utm_automata}. Using these models, a generic monolithic supervisor for a representative UAV was synthesized with the UltraDES library \cite{UltraDESAlves2023}. Following the scalable template approach  \cite{liu2019scalable}, this supervisory structure was subsequently instantiated for each of the four UAVs through event relabeling. Finally, each supervisor state was augmented with a weighting vector $W$ that penalizes energy consumption and corridor traversal time while incentivizing task completion.
\begin{figure*}[!htbp]
    \centering
    \begin{subfigure}[t]{0.27\linewidth}
        \centering
        \includegraphics[width=1\linewidth,trim={3mm 4mm 3mm 4mm}, clip]{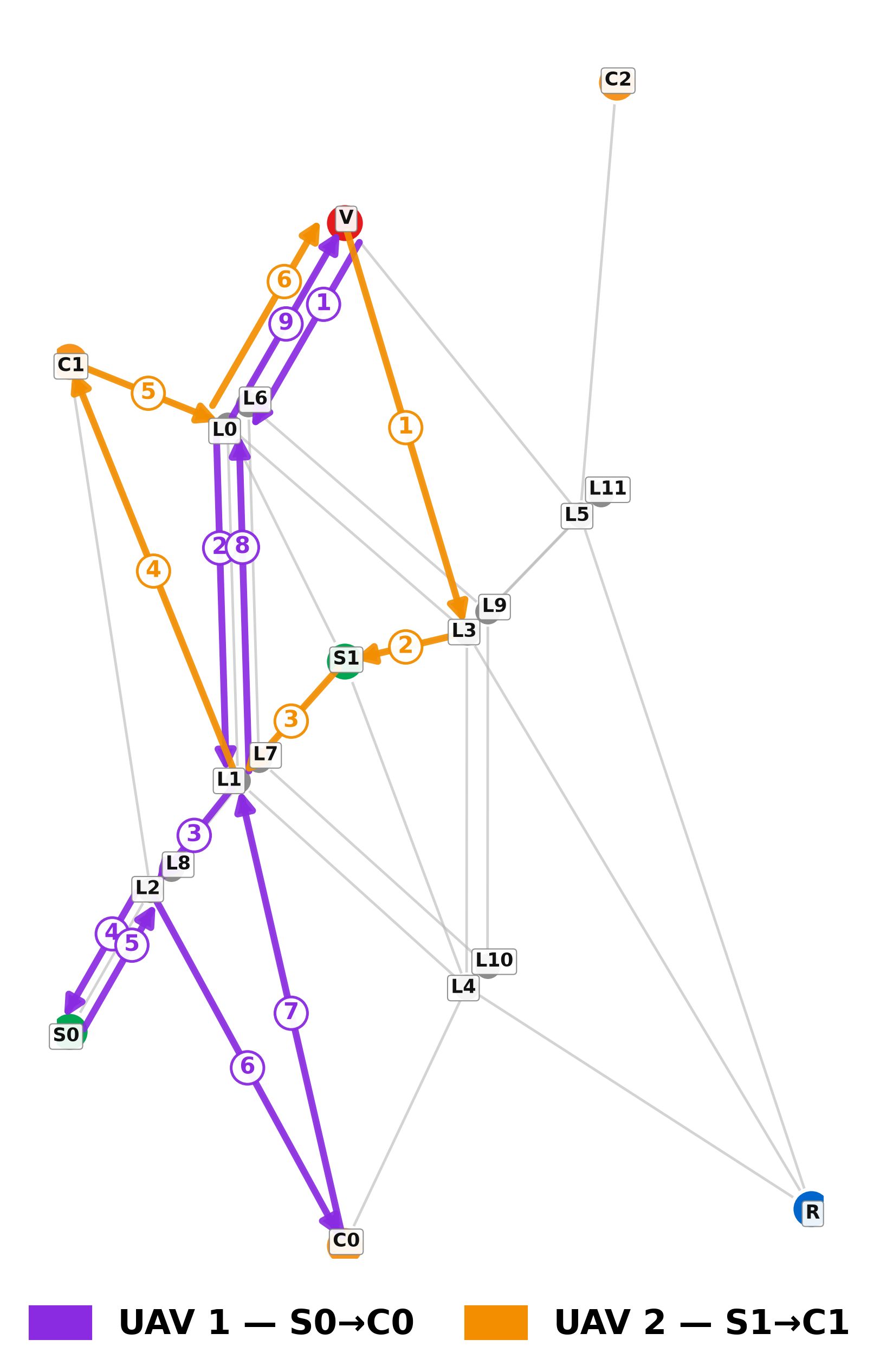}
        \caption{Routes for UAVs 1 and 2.}
        \label{fig:uav_routes_12}
    \end{subfigure}
    \hspace{0.025\linewidth}
    \begin{subfigure}[t]{0.25\linewidth}
        \centering
        \includegraphics[width=1\linewidth,trim={3mm 4mm 3mm 4mm}, clip]{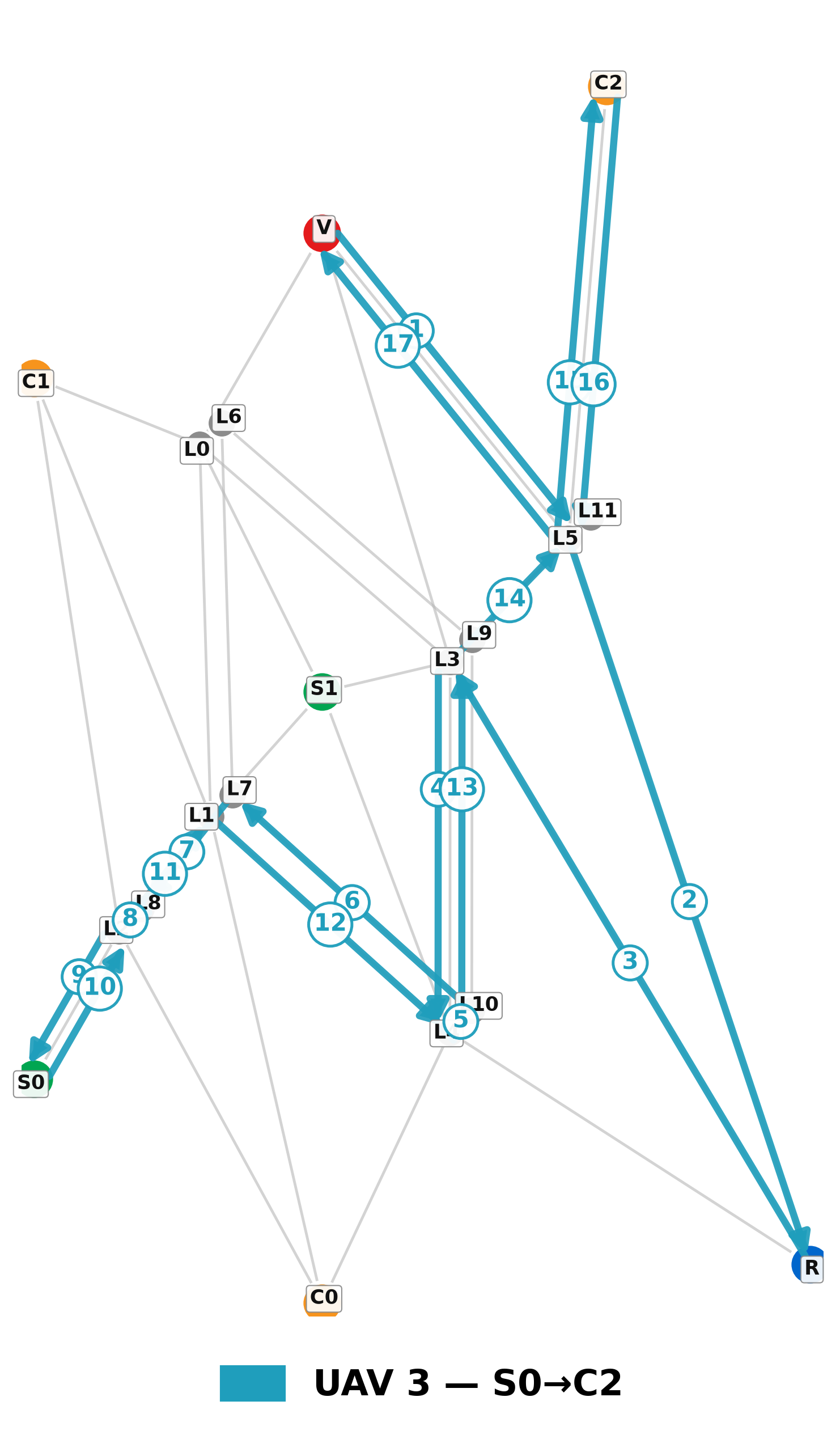}
        \caption{Route for UAV 3.}
        \label{fig:uav_routes_3}
    \end{subfigure}
    \hspace{0.025\linewidth}
    \begin{subfigure}[t]{0.25\linewidth}
        \centering
        \includegraphics[width=1\linewidth,trim={3mm 4mm 3mm 4mm}, clip]{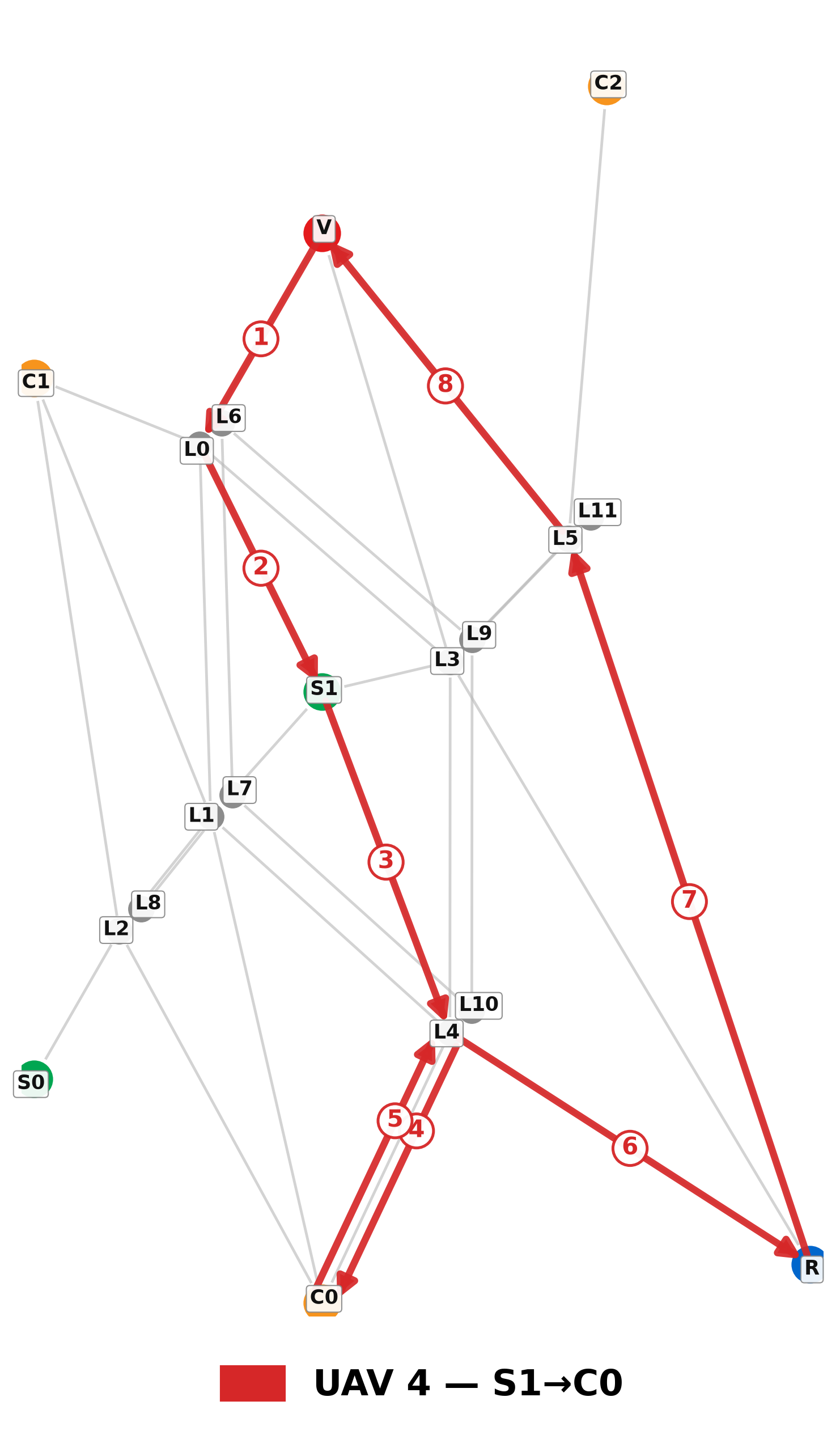}
        \caption{Route for UAV 4.}
        \label{fig:uav_routes_4}
    \end{subfigure}
    \caption{Routes of the four UAVs calculated with CP-SAT, Gurobi, and Z3.
    $H_{CP\text{-}SAT}=10$, $H_{\mathrm{MILP}}=11$, and $H_{\mathrm{Z3}}=11$.}
    \label{fig:routes}
\end{figure*}
During simulation, an orchestration layer coordinates the interactions among the local MPSCs, the UTM layer, and the UAV dynamic models. Prior to each optimization step, the UTM layer provides each UAV $A_i$ with its current prohibited-event set $\mathcal{P}_i(k)$, obtained from the global occupancy and reservation status of shared vertices and corridors. When a UAV selects a traversal-initiation event $t_{uv}$, the UTM validates resource availability before authorization. Upon clearance, the target edge and the destination vertex are reserved for that UAV. Following corridor transit and the occurrence of the uncontrollable completion event $r_{uv}$, the UTM updates the global airspace state and releases the occupied corridor.

\subsection{Results}
The proposed experiments evaluate the mission execution of the four UAVs under the MPSC framework using three representative solvers: CP-SAT\footnote{\url{https://developers.google.com/optimization/cp/cp_solver/}}, Gurobi\footnote{\url{https://www.gurobi.com}} and Z3\footnote{\url{http://research.microsoft.com/projects/z3}}. The experiments were performed on a computer with an Intel Core i9-9900K processor at 3.60 GHz (8 physical cores and 16 logical processors), 64 GB RAM, and Microsoft Windows 11 Education 64-bit (build 10.0.22000). At each decision instant, the corresponding optimization problem minimizes the objective function $J$ defined in \eqref{eq:funcao_objetivo} over the prediction horizon $H$. The resulting sequence of decisions determines the actual routes traversed by the fleet.

\begin{figure*}[!htbp]
    \centering    
    \includegraphics[width=1\linewidth,trim={3mm 4mm 3mm 4mm}, clip]{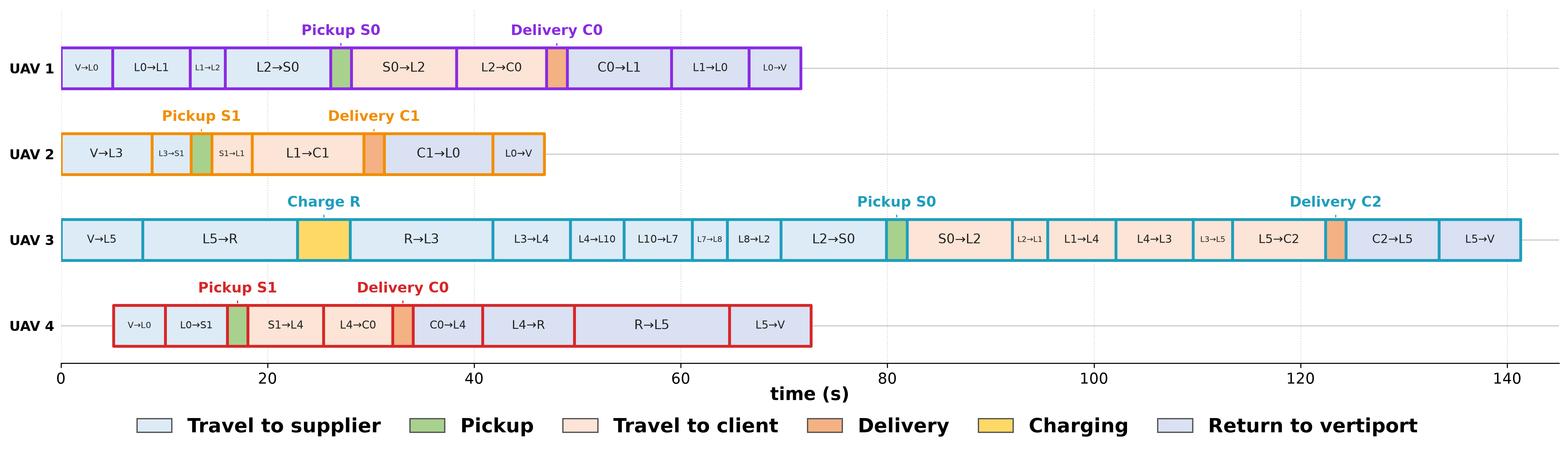} 
    \caption{Temporal evolution of the missions of all UAVs: $H_{CP-SAT}=10$, $H_{MILP}=11$, $H_{Z3}=11$.}   \label{fig:timeline}
\end{figure*}

Fig.~\ref{fig:routes} and~\ref{fig:timeline} show the planned spatial routes and corresponding mission execution timeline across the fleet, respectively. The CP-SAT solver successfully identified these optimal trajectories across all evaluated prediction horizon values $H$.

\begin{figure}[htbp]
\centerline{\includegraphics[width=1.02\columnwidth]{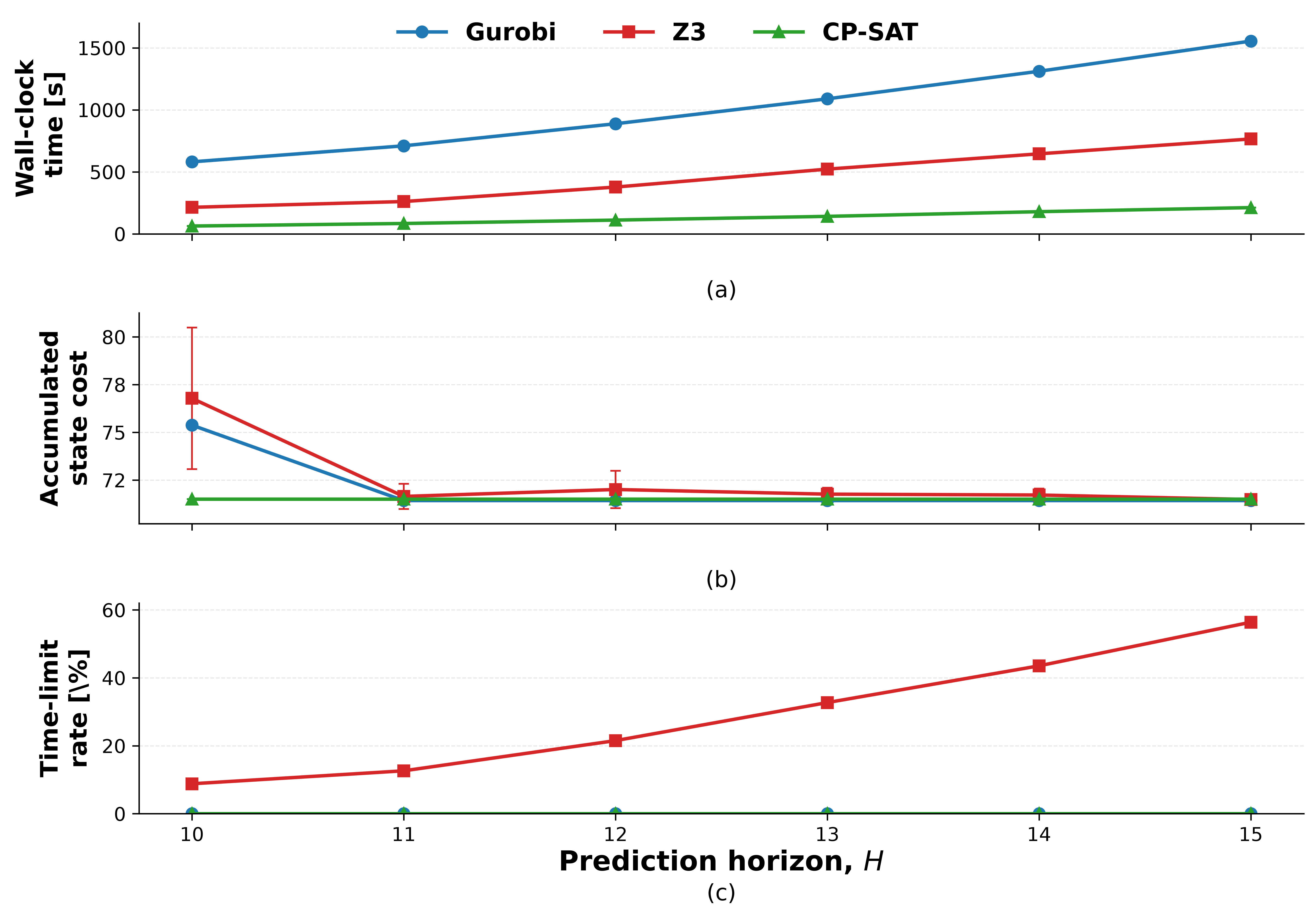}}
\caption{Comparison of solver performance over the prediction horizon $H$: (a) wall-clock time; (b) accumulated state cost; (c) time-limit rate.}
\label{fig:combined}
\end{figure}

CP-SAT, Gurobi and Z3 are evaluated with respect to computational performance
and solution behavior across increasing 
prediction horizon $H$ using three criteria
: (i) simulation wall-clock time, which assesses the computational scaling of each solver (Fig.~\ref{fig:combined}(a)); (ii) cumulative cost of visited states, which quantifies trajectory optimality and decision quality as $H$ expands (Fig.~\ref{fig:combined}(b)); (iii) timeout frequency,  which measures the rate at which the optimization reaches the prescribed execution time limit (Fig.~\ref{fig:combined}(c)). 

To ensure statistical significance, $N_{\mathrm{sim}} = 30$ independent simulation runs were executed for each solver at each prediction horizon depth $H$.

For a given performance metric $\zeta$, the mean value at prediction horizon $H$ is computed as
\begin{equation}
\bar{\zeta}(H)
=
\frac{1}{N_{\mathrm{sim}}}
\sum_{r=1}^{N_{\mathrm{sim}}}
\zeta_r(H).
\label{eq:mean_results}
\end{equation}
where $\zeta_r(H)$ denotes the value obtained in simulation run $r$. To characterize the variability among the 30 runs, the sample standard deviation is reported through error bars in Figs.~\ref{fig:combined}(a), \ref{fig:combined}(b) and \ref{fig:combined}(c) and computed as
\begin{equation}
s_\zeta(H)
=
\sqrt{
\frac{1}{N_{\mathrm{sim}}-1}
\sum_{r=1}^{N_{\mathrm{sim}}}
\left(\zeta_r(H)-\bar{\zeta}(H)\right)^2
}.
\label{eq:std_results}
\end{equation}
%

Independent runs may produce different admissible event sequences, and, consequently divergent cumulative state costs, particularly at decision steps characterized by non-unique optimal solutions. When multiple trajectories attain the same optimal objective value, solver may select different equivalent solutions across runs. The sample standard deviation therefore quantifies the variability of the resulting mission execution.


As shown in Fig.~\ref{fig:combined}(b), CP-SAT achieved the lowest cumulative state cost across most prediction horizons, tying with Gurobi and Z3 only in a few cases. In these instances, the solvers also generated the routes shown in Figs.~\ref{fig:routes} and~\ref{fig:timeline}. Notably, both Gurobi and Z3 required larger prediction horizons to reach the solution obtained by CP-SAT \cite{cpsatlp}.

Fig.~\ref{fig:combined}(c) shows the percentage of optimization instances that reached the prescribed time limit. For each solver and prediction horizon, the timeout rate is determined across all $N_{\mathrm{sim}}$ simulation runs as%
\begin{equation}
r(H)
=
\frac{N_{\mathrm{limit}}(H)}
{N_{\mathrm{opt}}(H)+N_{\mathrm{limit}}(H)}
\times 100\%,
\label{eq:time_limit_rate}
\end{equation}
where $N_{\mathrm{limit}}(H)$ is the total number of optimization calls that reached the time limit, and $N_{\mathrm{opt}}(H)$ denotes the number of calls for which optimality was certified.



To assess whether the observed performance differences among the three paradigms were statistically significant, pairwise comparisons were performed using Welch’s $t$-test \cite{welch1947generalization}. To control the family-wise error rate across multiple hypotheses, Holm’s correction \cite{holm1979simple} was applied at an overall significance level of $\alpha=0.05$.

Regarding computational time, statistically significant differences were found between all solver pairs at every evaluated planning horizon $H$. In all cases, the Holm-adjusted $p$-values remained below $0.001$, indicating that the observed differences are highly unlikely to result from random run-to-run variability.

Table~\ref{tab:cost_statistical_analysis} summarizes the pairwise comparisons of cumulative state cost. The performance gap involving SMT become more pronounced as the planning horizon increases, reaching relative differences of approximately $4$--$5\%$ for $H=13$ and $H=14$. Conversely, while CP-SAT and MILP present statistically significant differences for all evaluated horizons, their relative differences remain below $0.01\%$ for $H=11$--$15$, indicating practically equivalent accumulated costs over these horizons.
\begin{table}[!htbp]
\centering
\caption{Pairwise statistical comparison of the cumulative state cost using Welch's $t$-test with Holm correction.}
\label{tab:cost_statistical_analysis}
\resizebox{\columnwidth}{!}{%
\begin{tabular}{c cc cc cc}
\hline
& \multicolumn{2}{c}{CP-SAT vs. SMT}
& \multicolumn{2}{c}{CP-SAT vs. MILP}
& \multicolumn{2}{c}{SMT vs. MILP} \\
\cline{2-7}
$H$
& $p_{\mathrm{Holm}}$
& $\Delta_{\mathrm{rel}}$ (\%)
& $p_{\mathrm{Holm}}$
& $\Delta_{\mathrm{rel}}$ (\%)
& $p_{\mathrm{Holm}}$
& $\Delta_{\mathrm{rel}}$ (\%) \\
\hline

10 & $\mathbf{<0.001}$ & 2.4350
   & $\mathbf{<0.001}$ & 1.8072
   & 0.0507 & 0.6434 \\

11 & 0.1658 & 0.8023
   & $\mathbf{<0.001}$ & 0.0097
   & 0.1658 & 0.8186 \\

12 & $\mathbf{0.0058}$ & 2.3025
   & $\mathbf{<0.001}$ & 0.0092
   & $\mathbf{0.0058}$ & 2.3662 \\

13 & $\mathbf{<0.001}$ & 4.8102
   & $\mathbf{<0.001}$ & 0.0048
   & $\mathbf{<0.001}$ & 5.0583 \\

14 & $\mathbf{<0.001}$ & 4.2443
   & $\mathbf{<0.001}$ & 0.0081
   & $\mathbf{<0.001}$ & 4.4409 \\

15 & $\mathbf{0.0119}$ & 2.4209
   & $\mathbf{<0.001}$ & 0.0028
   & $\mathbf{0.0119}$ & 2.4838 \\

\hline
\end{tabular}%
}
\begin{flushleft}
\footnotesize
Bold $p$-values indicate statistically significant differences
($p_{\mathrm{Holm}}<0.05$).
$\Delta_{\mathrm{rel}}$ represents the relative difference between
the mean cumulative state costs of each pair.
\end{flushleft}
\end{table}
%
%
%
\section{Conclusion}

The results demonstrated the efficacy and computational tractability of the proposed MPSC framework for multi-UAV traffic management. Among the evaluated paradigms, CP-SAT exhibited the best overall performance, achieving up to a 6.4-fold average speedup over Gurobi while consistently certifying optimality and producing consistent trajectories across all prediction horizons $H$. Although Z3 also outperformed Gurobi in computation time, its capacity to certify optimality degraded significantly as the prediction horizon expanded, leading to increased timeout rates and suboptimal costs. Future work will investigate integrating low-level continuous dynamics into the supervisory automaton, notably explicit battery state-of-charge models to capture charging profiles and nonlinear energy dissipation during multi-mission execution.


\balance
\bibliographystyle{IEEEtran}
\bibliography{references}

\end{document}